\documentclass[twocolumn,showpacs,preprintnumbers,amsmath,amssymb]{revtex4-1}
\usepackage{comment} 
\usepackage{graphicx}
\usepackage{dcolumn}
\usepackage{bm}
\usepackage[compact]{titlesec}

\usepackage{graphicx}
\usepackage{subcaption}
\usepackage{float}
\usepackage{bm}
\usepackage{microtype}

\usepackage{xcolor}

\usepackage{hyperref}
\newcommand{\rmd}{\textrm{d}}

\begin{document}

\preprint{CTPU-PTC-26-19}
\title{A Pseudospectral Gram Matrix Approach to Green’s Function Reconstruction for Late-Time Tails}

\author{Young-Hwan Hyun}
\email{younghwan.hyun@gmail.com}
\affiliation{Department of Physics, Chung-Ang University, Seoul 06974, Republic of Korea}


\author{Miok Park}
\email{miokpark76@gmail.com}
\affiliation{{Center for Theoretical Physics of the Universe, Institute for Basic Science, Daejeon 34126, 
Korea}}
\affiliation{Department of Physics Education, Pusan National University, Busan 46241, Republic of Korea}

\begin{abstract}
\noindent  
We investigate how low-frequency, purely imaginary eigenvalues obtained by a Chebyshev pseudospectral method relate to late-time tails of a massless Klein--Gordon field on black hole backgrounds. Using a Gram matrix and a smooth source, we reconstruct the Green's function from numerical eigenpairs. For the Schwarzschild black hole, we recover the low-frequency scaling of the branch-cut discontinuity, $|s|^{2\ell+2}$ at timelike infinity and $|s|^{\ell+1}$ at null infinity, in agreement with analytical results obtained using the Wronskian formulation.
\end{abstract}

                             
\maketitle

\textbf{Introduction.}--- Black hole quasinormal modes (QNMs) provide a theoretical basis for interpreting gravitational-wave ringdown signals and probing the properties of merger remnants~\cite{Berti:2009kk}. Recent observations, particularly GW250114, have enabled detailed analyses of the dominant mode and its first overtone, strengthening tests of the Kerr nature of black holes~\cite{LIGOScientific:2025wao}. These advances motivate a more complete understanding of black hole perturbations beyond the QNM-dominated regime.

As open systems, black holes admit purely ingoing and outgoing boundary conditions at the horizon and infinity, respectively. The resulting non-self-adjoint spectral problem generally yields complex QNM frequencies and nonorthogonal eigenfunctions~\cite{Berti:2009kk,Jaramillo:2020tuu}.
Beyond the prompt signal, the linear response comprises a discrete sum over QNMs associated with the poles of the frequency-domain Green's function and a continuous contribution from its logarithmic branch cut. The latter gives rise to power-law tails that dominate at late times. For Schwarzschild black holes, this asymptotic decay is known as Price's law~\cite{PhysRevD.5.2419,Kokkotas:1999bd,Ching:1995tj,2brx-xnyr}.
Analytical studies of such tails have also been extended to hairy black holes in Einstein--scalar--Gauss--Bonnet theory~\cite{Hyun:2024sfv}.
These tails may also be relevant to future gravitational-wave observations with LISA~\cite{colpi2024lisadefinitionstudyreport}.

Pseudospectral methods yield eigenpairs beyond identifiable QNMs~\cite{Jansen:2017oag,Besson:2024adi}. Building on earlier spectral decompositions~\cite{Ansorg:2016ztf}, previous work reproduced late-time tails for specific initial data using weighted sums of purely imaginary modes~\cite{Besson:2024adi}. Here, we construct an approximate Green's function for massless Klein--Gordon perturbations on black hole backgrounds using numerical eigenpairs and a smooth source, without specifying initial data. By comparing the reconstructed Green's function with its analytical counterpart for a Schwarzschild black hole, we aim to clarify whether these purely imaginary modes encode the logarithmic branch-cut contribution and reproduce its low-frequency scaling at timelike and null infinity.

\textbf{Green's function via Wronskian.}--- We consider the static and spherically symmetric metric ansatz
\begin{align}
\rmd s^2 = - A(r)\rmd t^2 +\frac{1}{B(r)} \rmd r^2 +r^2 \rmd \Omega_2^2.
\end{align}
Using the tortoise coordinate $x$ and taking Laplace transformation, the Klein-Gordon equation turns into
\begin{align}
&\bigg[ \partial_x^2 - s^2 - V_{\textrm{eff}}(r)\bigg] \hat{\varphi}(s,x) = \mathcal{J}(s,x)  \label{eq:LPperturbRS}\\
&\mathcal{J}(s, x) = - \partial_t \varphi(t, x)|_{t=0} - s \varphi(t, x)|_{t=0} . \label{eq:GreensJ}
\end{align}
where
\begin{align}
V_{\textrm{eff}}(r) = A(r)\bigg[\frac{\ell(\ell+1)}{r^2} + \frac{B(r)}{2r} \bigg(\frac{A'(r)}{A(r)} + \frac{B'(r)}{B(r)} \bigg) \bigg]
\end{align}
where $\ell$ denotes the spherical-harmonic multipole number. The Green's function to the solution is written as
\begin{equation}
 \hat{G}(s;x,x')=\frac{\hat \varphi_-(s,x_<)\hat \varphi_+(s,x_>)}{\mathcal W_x},
 \label{eq:wronskian}
\end{equation}
where $x_< =\min(x,x')$, $x_> =\max(x,x')$ and $\mathcal{W}_x$ is the Wronskian in the $x$-coordinate.  Two independent homogeneous solutions $\hat{\varphi}_{-}$ and  $\hat{\varphi}_{+}$ are obtained with $\mathcal{J}(s, x) = 0$ satisfying the ingoing and the outgoing boundary condition at the horizon and at spatial infinity, respectively. The Green function for (\ref{eq:LPperturbRS}) can be decomposed into three contributions:
\begin{align}
G(t, x, x')  =G_{\textrm{QNM}}+ G_{\textrm{Branch cut}}+ G_{\textrm{quarter circles}},
\end{align}
where the branch contribution follows from the discontinuity
\begin{align}
\Delta \hat{G} = \hat G(s,x,x')-\hat G(se^{2\pi i},x,x'). \label{eq:GreenB}
\end{align}
Here, \(\hat G(se^{2\pi i},x,x')\) is obtained by counterclockwise analytic continuation from the lower to the upper side of the cut around \(s=0\). Two solutions are expressed by the Whittaker functions ($M_{k,\mu}$) and ($W_{k,\mu}$) as
\begin{align}
&\hat{\varphi}_{-} (s,r) = P(r) M_{k,\mu}(2 r s), \\
&\hat{\varphi}_{+} (s,r) = P(r) W_{k,\mu}(2 r s) , \; \; P(r) =\sqrt[-4]{A(r) B(r)} 
\end{align}
which have properties of 
\begin{align}
M_{k, \mu} (y e^{2 \pi i }) &= M_{k, \mu} (y), \\
W_{k, \mu} (y e^{2 \pi i }) &= W_{k, \mu} (y)  + \beta_{\mu}(k) M_{k, \mu} (y)
\end{align}
where the subscript is $k=\frac{A_1 +B_1 }{2} s, \; \mu = \ell + \frac{1}{2}, \; y = 2 r s$.
$A_1$ and $B_1$ are the coefficient of $1/r$ factor of the asymptotic expansion of the metric $A(r)$ and $B(r)$ at infinity. Since $W_{k, \mu}$ function generally contains the Logarithmic term ($\log y$) for $\mu = \ell + \frac{1}{2}$ with $\ell \in \mathbb{Z}$, the discontinuity after $2 \pi i$ of $y$ appears associated with $\beta_{\mu}(k)$. This monodromy coefficient $\beta_{\mu}(k)$ is given by
\begin{align}
\beta_{\mu}(k) &= \frac{2 \pi i}{\Gamma(- \mu +\frac{1}{2} -k) \Gamma(2 \mu + 1)} \\
&=\frac{2\pi i(-1)^{\ell+1}\ell!}{(2\ell+1)!}\,k+O(k^2),\; \; \;  (k\to0 )
\end{align}
and the Wronskian is
\begin{align}
\mathcal{W}_x &= \sqrt{AB}\mathcal{W}_r  = - 2 s  \frac{\Gamma(2 \mu + 1)}{\Gamma(\mu + \frac{1}{2} - k)} \\
&= -2s\frac{(2\ell+1)!}{\ell!} \left[1+O(k)\right], \; \; \;  (k\to0 ).
\end{align}
In the limit $k\rightarrow 0$, both of $\beta_{\mu}(k)$ and $\mathcal{W}_x$ are proportional to $s$. Discontinuity of the Green's function is given by
\begin{align}
&\Delta \hat{G}  \approx - \frac{\beta_{\mu}(k)}{\sqrt{AB}\; \mathcal{W}_r } P(r) P(r') M_{k,\mu}(2sr)M_{k,\mu}(2sr'),
\end{align}
and for small $rs$, $M_{k,\mu}$ function expands as
\begin{align}
M_{k,\mu}(2sr) = (2 s r)^{\ell+1} \bigg[ 1 - \frac{k sr}{\ell + 1} + O((sr)^2) \bigg].
\end{align} 
We firstly consider timelike-infinity limit, ($rs \ll 1$ and $r's \ll 1$), followed by $k \rightarrow 0$, and find 
\begin{align}
\hat{G}_B \approx &\, \pi i \, C_l (r,r') \frac{k}{s}(2sr)^{\ell+1}(2sr')^{\ell+1} \left[1+O(s^2)\right] \label{eq:WGtimelike}
\end{align}
where
\begin{align}
C_l (r,r') = \frac{(-1)^{\ell+1}(\ell!)^2}{[(2\ell+1)!]^2} P(r)P(r') 
\end{align}
and hence the leading small-$s$ behaviour becomes
\begin{align}
\hat{G}_{B}(s;r,r')\sim s^{2 \ell+2}. \label{eq:hatGBtl}
\end{align}
Similarly, in the null-infinity limit, $r \rightarrow \infty$ with $rs$ held fixed and $r's \ll 1$, followed by $k \rightarrow 0$, we obtain
\begin{align}
&\hat{G}_B \approx \pi i \, C_l (r,r') \frac{k}{s}\, (2sr')^{\ell+1}  M_{0,\mu} (2rs) \left[1+O(s^2) \right]  \label{eq:WGnulllike}
\end{align}
and therefore
\begin{align}
\hat{G}_{B}(s;r,r')\sim s^{\ell+1} \label{eq:hatGBnl}
\end{align}
at the leading small-$s$ behaviour. 

In the time domain, (\ref{eq:hatGBtl}) and (\ref{eq:hatGBnl}) correspond to the Price-law decay at timelike infinity $G_{B}(t;r,r')\sim t^{-(2 \ell +3)}$ and null infinity $G_{B} (u;r,r')\sim u^{-(\ell+2)}$, which are independent of the source or initial data.

\textbf{Pseudo-spectral method.---} We rewrite (\ref{eq:LPperturbRS}) in EF coordinate with $r=1/z$
and $s=-i\omega$ and redefine the scalar field $\Phi(z)$ to be $\tilde{\Phi} (z)$ to apply the boundary condition,
	\begin{align}
			\Phi(z) = e^{\frac{2 i \omega}{z}}z^{2 i A_1 \omega} \tilde{\Phi} (z).  
	\end{align} 
For \(|\omega|/z\ll1\) with fixed \(A_1\), (23) yields \(\Phi(z)\simeq\tilde{\Phi}(z)\), so their Green's functions agree to leading order. Plugging the Schwarzschild solution, it turns to
	\begin{align}
	\mathcal{L}_{\omega^2} \tilde{\Phi}(z) = (\alpha + \beta_1 \omega + \beta_2 \omega^2)\tilde{\Phi}(z) = 0 \label{eq:Lw2}
	\end{align}
where the coefficients $\alpha$,$\beta_1$, and $\beta_2$ are defined by
	\begin{align}
	\alpha &= z^3 (2 M z-1) \partial_z^2 +2 M z^3 \partial_z + \ell( \ell +1)z, \\
	\beta_1 &=-2 i z \left(8 M^2 z^2-1\right) \partial_z -2 i, \\
	\beta_2 &=-16 M^2 z (2 M z+1).
	\end{align}
To cast this equation as a linear eigenvalue problem in $\omega$, we express it in matrix form as follows \cite{Jansen:2017oag}
\begin{align}
\bigg(\mathcal{L}_{M} - \omega  \bigg) y = (\tilde{\beta}^{-1}\tilde{\alpha} - \omega) y = 0. \label{eq:LM}
\end{align}
		where $\mathcal{L}_M$ is which is $2 \times 2$ block differential operator matrix and
		\begin{align}
			\tilde{\alpha} = \begin{pmatrix}
			\alpha & \beta_1 \\
			0 & I
			\end{pmatrix}, \qquad 
			\tilde{\beta} = \begin{pmatrix}
			0 & -\beta_2 \\
			I & 0
			\end{pmatrix}.
		\end{align}
We discretize the spatial domain using the Chebyshev–Gauss–Lobatto grid, $x_j=\cos\left(\frac{j\pi}{n}\right), \; j=0,1,\ldots,n,$ and rescale the grid points to $z_j$, such that $0\leq z_j\leq1$. Solving eigenvalues ($\omega_p$) and eigenvectors ($v_p$) for $\mathcal{L}_{M}$ on a given number of grid ($n$), 
\begin{align}
	\mathcal{L}_{M}(v_p) =  \omega_p v_p \label{eq:eigenvEq}
\end{align}
it yields $p$ numbers of eigenvalues $(\omega_p)$ with corresponding eigenvectors $(v_p)$ and $p = n+1$. We employ Chebyshev polynomials $T_n(z_j)$ to express the eigenvectors by
	\begin{align}
	&v_p(z_j) = \begin{pmatrix} \tilde{\phi}_p(z_j) \\ \omega_p \tilde{\phi}_p(z_j) \end{pmatrix} = \begin{pmatrix} \sum_{n=0}^{\infty} T_n(z_j) C_{np} \\  \omega_p \sum_{n=0}^{\infty}  T_n(z_j) C_{np} \end{pmatrix}.  \label{eq:vp}
	\end{align}
In general, Chebyshev polynomials $T_n(x)$ is orthogonal and complete. 

\begin{figure}[b]
\center
\includegraphics[width=0.41 \textwidth]{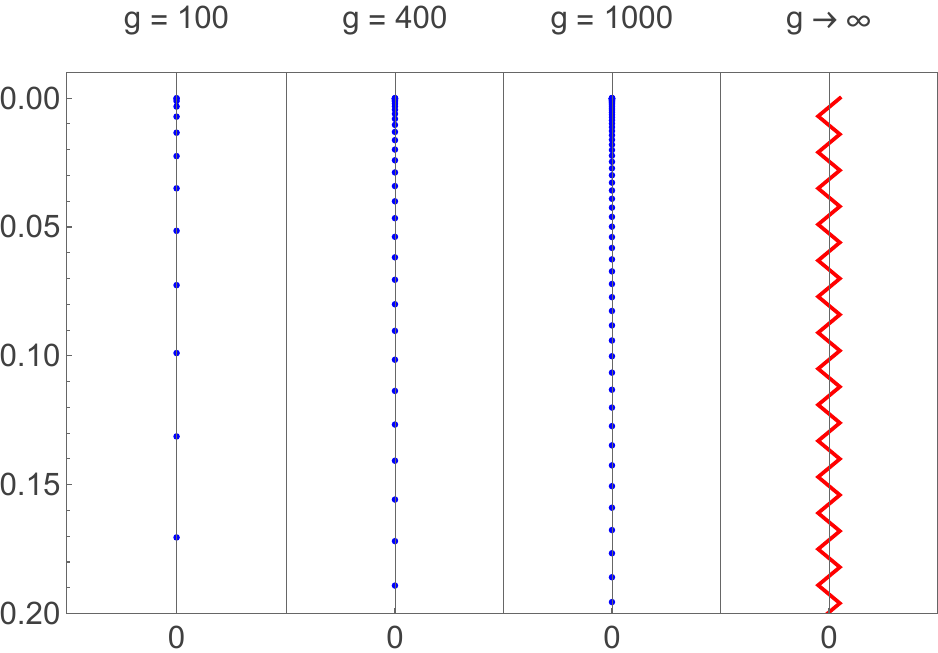}
\caption{Purely imaginary eigenfrequencies (blue dots) for different grid resolutions $g$ and a schematic illustration of the expected branch cut (red) as $g\to\infty$.}
\label{fig:pureimpoles}
\end{figure}

\textbf{Our assumption.---} Solving the eigenvalue problem in (\ref{eq:LM}) using the pseudo-spectral method, some eigenvalues can be identified as QNMs, whereas the physical interpretation of many other eigenvalues remains unclear. Here, we focus on the purely imaginary frequencies, which emerge systematically as the number of grid points is increased. We conjecture that these eigenfrequencies provide a discrete numerical representation of the branch cut, and further suspect that, as the grid resolution is increased, their distribution will more closely reproduce the continuum structure and associated properties of the branch cut as illustrated in Fig\ref{fig:pureimpoles}. Based on this conjecture, we construct the Green's function directly from the numerically computed eigenvalues and eigenvectors and use the Sokhotski–Plemelj relation to extract a quantity analogous to a spectral density. We then compare its behavior with the analytic predictions in (\ref{eq:WGtimelike}) and (\ref{eq:WGnulllike}). To this end, we focus on the low-frequency regime corresponding to the limit $A_1 s \to 0$ used in the analytic calculation. 

\textbf{Construction of Green's function.---} To construct the inverse of \(\mathcal L_M\), we consider the inhomogeneous equation \(\mathcal L_My=f\) with $y = \sum_p a_p v_p$.  Using the inner product of Chebyshev polynomials, 
\begin{align}
	&\langle v_q, f \rangle =  \sum_{p} \int^{1}_{0} \frac{v_q^{\dagger} (z)  v_{p}(z)  \rmd z}{\sqrt{z-z^2}} ~ \omega_p a_{p} 
\end{align}
the expansion coefficient $a_p$ takes a form of
\begin{align}
	a_p= \frac{1}{\omega_p} \sum_{q} [\mathbb{A}^{-1}]_{pq} \langle v_q, f \rangle. \label{eq:ap}
\end{align}
where $\mathbb{A}_{qp}$ is defined as follows
\begin{align}
\langle v_q, v_p \rangle =(1+\omega_q^*\omega_p)\,\mathbb{C}_{qp} = \mathbb{A}_{qp}, \; \;  \mathbb{C}_{qp}\equiv \langle\widetilde\phi_q,\widetilde\phi_p\rangle.
\end{align}
Using (\ref{eq:ap}), we obtain
 \begin{align}
	y \approx \sum_{p}  v_p a_p=  \int^{1}_{0} \hat{G}_M (z, z') f(z') \frac{\rmd z'}{\sqrt{z'-z'^2}}  \label{eq:yGreensf}
 \end{align}
where the Green's function for $\mathcal{L}_M$ can be read 
\begin{align}
\hat{G}_M (z, z') =  \sum_{p,q} \frac{v_p(z)  [\mathbb{A}^{-1}]_{pq} v_q^{\dagger} (z')}{\omega_p}. 
\end{align}
Now we replace $s=-i \omega$ and construct the Green function for the shifted operator :
\begin{align}
\mathcal{L}_{M_{s}}  y(s; z) = [ \mathcal{L}_{M}  - i s I ] y (s; z) = \mathcal{J}(s;z)
\end{align}
where $\mathcal J(s;z)$ is the two-component source obtained from (\ref{eq:LPperturbRS}). Then the solution is obtained by
\begin{align}
&y(s;z) = \int^{1}_{0}  \hat{G}_{M_{s}} (s; z, z') \mathcal{J}(s; z') \frac{\rmd z'}{\sqrt{z'-z'^2}}  , \\
&\hat{G}_{M_{s}} (s; z, z') =  \sum_{p,q} \frac{v_p(z)  [\mathbb{A}^{-1}]_{pq} v_q^{\dagger} (z')}{\omega_p - i s}. 
\end{align}
Retaining only modes with purely imaginary eigenfrequencies of small magnitude, we construct a truncated Green’s function that satisfies
\begin{align}
(\mathcal{L}_{M_{s}} )_z  \hat{G}_{M_{s}} (s; z, z') = \mathbb{P}(z,z') \label{eq:LMw}
\end{align}
where $\mathbb{P}$ is the projector onto the subspace spanned by the retained eigenmodes
\begin{align}
	\sum_{p,q} |v_{q} \rangle [\mathbb{A}^{-1}]_{qp} \langle v_p| = \mathbb{P}, \qquad  \mathbb{P}^2 =  \mathbb{P}.
\end{align}
Writing the block components of $\hat{G}_{M_s}$ and $\mathbb{P}$ as $\hat{G}_{ij}$ and $\mathbb{P}_{ij}$, respectively, the equation (\ref{eq:LMw}) yields
\begin{align}
&(\mathcal{L}_{s^2})_z \hat{G}_{11} (s;z,z') = - \mathcal{L}_{\beta} \mathbb{P}_{11} - \beta_2 \mathbb{P}_{21}, \label{eq:hatG11} \\
&(\mathcal{L}_{s^2})_z \hat{G}_{12} (s;z,z') = - \mathcal{L}_{\beta} \mathbb{P}_{12} - \beta_2 \mathbb{P}_{22}, \label{eq:hatG12} 
\end{align}
where $\mathcal{L}_{s^2}=\alpha + \beta_1 i s + \beta_2 (i s)^2$ and $ \mathcal{L}_{\beta} = \beta_1 + i s \beta_2$.  Introducing the linear combination
\begin{align}
\hat{G}_{112}\equiv\hat{G}_{11}+is_q\hat{G}_{12},
\end{align}
we obtain from \eqref{eq:hatG11} and \eqref{eq:hatG12}
\begin{align}
(\mathcal{L}_{s^2})_z\hat{G}_{112} =-\bigl(\mathcal{L}_{\beta}+is_q\beta_2\bigr) \mathbb{P}_{11}\equiv K_s. \label{eq:G112}
\end{align}
Our goal is to construct a Green's function $\hat{G}_{s^2}(s;z,z')$ satisfying
\begin{align}
(\mathcal{L}_{s^2})_z\hat{G}_{s^2}&=(\mathcal{L}_{s^2})_z \bigl(\hat{G}_{\mathrm{reg}}+\hat{H}_s\bigr)=\delta_{\mu}(z-z')
\label{eq:Gs2}
\end{align}
where $\delta_{\mu} = \sqrt{z'-z'^2} \; \delta$. Since $\hat{G}_{\mathrm{reg}}$ is constructed from numerical eigenfunctions represented by finite Chebyshev expansions, both $\hat{G}_{\mathrm{reg}}$ and its first derivative are continuous across $z=z'$. To incorporate the required derivative discontinuity, we introduce
\begin{align}
\hat{H}_s(z,z')
=\Theta(z'-z)\chi(z)h_s(z,z'),
\label{eq:Hs}
\end{align}
where $\Theta$ is the Heaviside step function and $\chi$ is a smooth cutoff that equals unity near $z=z’$ and vanishes near $z=0$. This choice preserves the jump condition without affecting the boundary conditions. Writing $\mathcal{L}_{s^2} = a_2 \partial_z^2 + a_1 \partial_z + a_0$, we define $h_s$ by
\begin{align}
(\mathcal{L}_{s^2})_z h_s &= 0,\\
h_s(z',z') &= 0,\; \; 
\left.\partial_z h_s(z,z')\right|_{z=z'}
=-\frac{\sqrt{z'-z'^2}}{a_2(z')}.
\end{align}
Substituting ($\ref{eq:Hs}$) into ($\ref{eq:Gs2}$) yields 
\begin{align}
(\mathcal{L}_{s^2})_{z} \hat{G}_{\textrm{reg.}} &= -(a_2 \chi'' + a_1 \chi') h_s - 2 a_2 \chi' h_s' \nonumber\\
&\equiv \mathcal{S}(s;z,z'). \label{eq:bs}
\end{align} 
For the numerical implementation, we construct the smooth cutoff function $\chi(z)$ using the regularized incomplete beta function $I_{(z-a)/(b-a)}(m+1,m+1)$ for $a<z<b$, with $a=0.3$, $b=0.7$, and $m=128$ and compute the homogeneous solution $h_s(z,z')$ through successive Taylor expansions from the source point $z=z'$ to the center of the transition region at $z=0.5$. 

For (\ref{eq:G112}) to be consistent with (\ref{eq:bs}), we seek a kernel $Q$ such that $K_s \circ Q = \mathcal{S}(s)$ and write
		\begin{align}
		\hat{G}_{\textrm{reg.}} = \hat{G}_{112} \circ Q. \label{eq:Greg}
		\end{align}
Here the operator $K_s$ can generate polynomial components of higher degree than those retained in the selected modes. Then its output need not lie entirely within $\mathcal{V}_N=\operatorname{span}\{\widetilde\phi_p\}$. Thus we expect a form of
			\begin{align}
			&K_{s} \tilde{\phi}_q = \sum^{n}_{r=1} \tilde{\phi}_r M_{rq} (s) + R_q(s). \label{eq:residual}
  			\end{align}
Since the residual $R_q(s)=(I-P)K_s\tilde\phi_q$ satisfies $\langle\tilde\phi_p,R_q(s)\rangle=0$ for every retained mode $ \tilde\phi_p$, we obtain
	\begin{align}
	B_{pq}(s) = \langle \tilde{\phi}_p, K_{s} \tilde{\phi}_q \rangle = \sum_r \mathbb{C}_{pr} M_{rq} (s). 
	\end{align}
	We use this relation to determine $Q$ within $\mathcal V_N$
\begin{align}
	Q(s; z,z') = \sum^{N}_{m,n=1} \tilde{\phi}_{m}(z) q_m(s;z'). 
\end{align}
Using $K_{s} \circ Q = \mathcal{S}$ yields $q= (\mathbb{C} M)^{-1} \langle \tilde{\phi}, \mathcal{S} \rangle = B^{-1} \langle  \tilde{\phi}, \mathcal{S} \rangle $. Then the greens function in (\ref{eq:Gs2}) turns to
\begin{align}
	\hat{G}_{s^2} 
	= &\hat{H}_S +  \sum T_n(z) C_{np} \frac{[B^{-1}(s)]_{pq}}{(\omega_p - i s)} \langle \tilde{\phi}_q, \mathcal{S} \rangle  \\
	\equiv & \hat{H}_S + \sum_{p} \frac{R_p(s; z,z')}{i(s_p- s)}. \label{eq:Gw2}
\end{align}
Assuming that the discrete poles $s_p=-i\omega_p$ accumulate along the branch cut in the continuum limit, the corresponding spectral contribution takes the form of a Cauchy transform,
\begin{align}
\hat{G}_{s^2}^{\mathrm{cut}}(s)
=\int_{\mathcal C}
\frac{\rho(\lambda)}{\lambda-s}\,\rmd\lambda.
\label{eq:Cauchy}
\end{align}
Since $\hat{H}_s$ is analytic across the branch cut, it does not contribute to the discontinuity. The Sokhotski--Plemelj formula then yields
\begin{align}
\operatorname{Disc}\hat{G}_{s^2}(s) \equiv(\hat{G}_{s^2})_- -(\hat{G}_{s^2})_+ =-2\pi i\rho(s).
\label{eq:SP}
\end{align}
Here $\rho(s)$ defines the continuum spectral density, whereas (\ref{eq:Gw2}) involves a discrete spectrum. We therefore define a corresponding spectral-density-like quantity $\rho(s_p; z,z')$ :
\begin{align}
	&\rho(s_p; z, z') =\frac{R_p(s_p; z,z')}{i \Delta s_p} \label{eq:rhos} \\ 
	&\Delta s_1 = \frac{s_2 + s_1}{2}, \; \; \Delta s_p = \frac{s_{p+1} - s_{p-1}}{2}
\end{align}
where $1< p < n-1$.

To be consistent with the analytic calculation of $\hat{G}_B$ in (\ref{eq:WGtimelike}) and (\ref{eq:WGnulllike}), we expect that the spectral-density-like quantity yields the same power of $s$ as $\hat{G}_B$
\begin{align}
	&\hat{G}_B(s) \propto \rho(s_p) \sim \begin{cases}
		s^{2 \ell +2} , \; \; \textrm{for timelike infinity} \\
		s^{\ell+1}, \; \; \; \; \textrm{for nulllike infinity}  \label{eq:GBpowerofw}
		\end{cases} 
\end{align}

\textbf{Results.---} Evaluating $\rho(s_p)$ with the numerical data for different number of grid and various $\ell$ ($\ell=0,1, \cdots, 5$), we examine whether its power-law dependence on $s$ agrees with (\ref{eq:GBpowerofw}). We retain the equal number of eigenvalues with the grid and define the two-point logarithmic slope
\begin{align}
\alpha_p= \frac{\log |\rho(s_{p+1})|-\log |\rho(s_p)|} {\log |s_{p+1}|-\log |s_p|}. \label{eq:loglogslope}
\end{align}

\begin{figure*}[t]
\centering
\includegraphics[width=\textwidth]{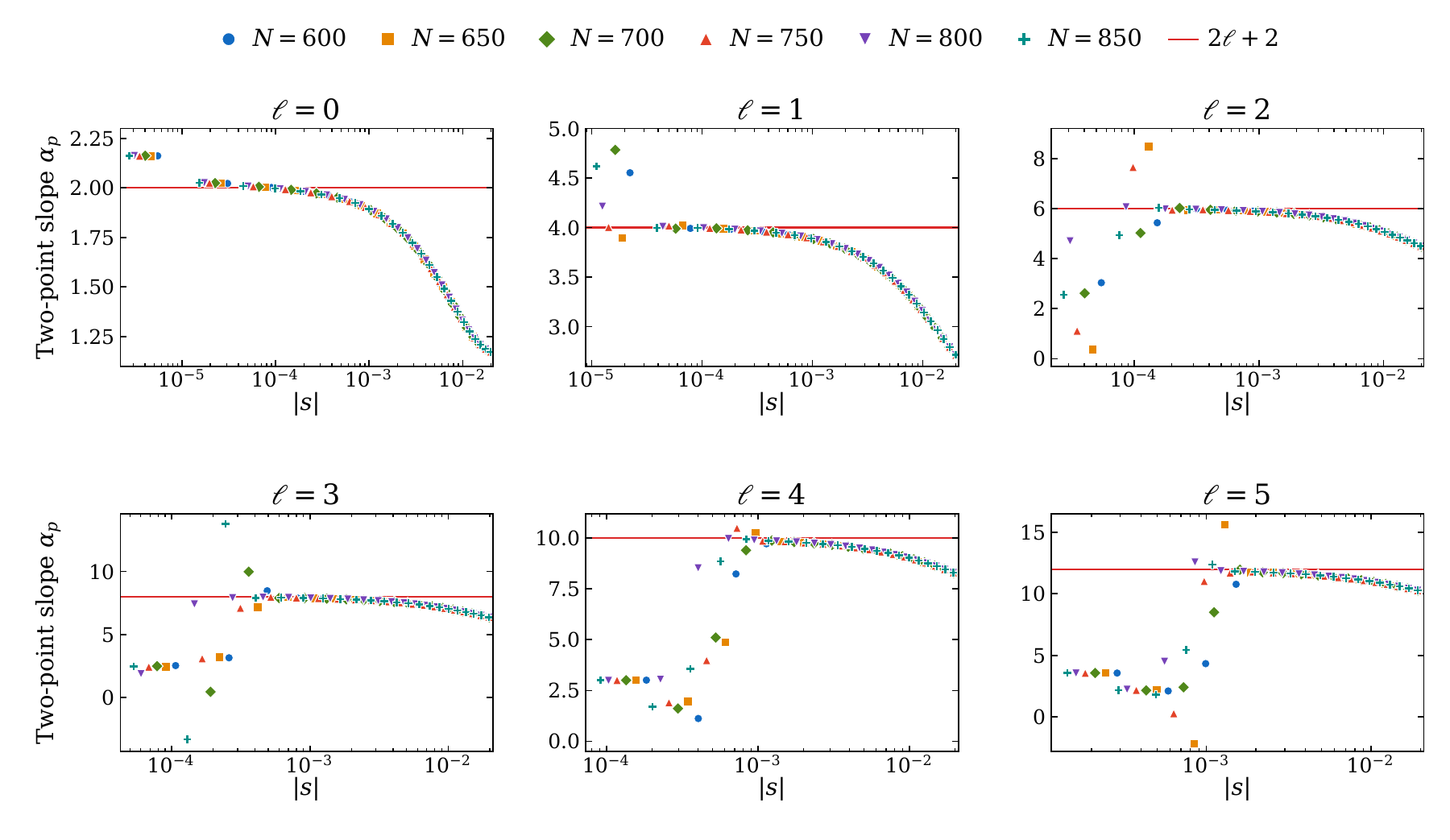}
\caption{two point slopes for various $\ell$ and the number of grid at the timelike infinity limit. Red solid lines mark the analytic prediction $2\ell+2$.}
\label{fig:rhoslopeTL}
\end{figure*}

\begin{figure*}[t]
\centering
\includegraphics[width=\textwidth]{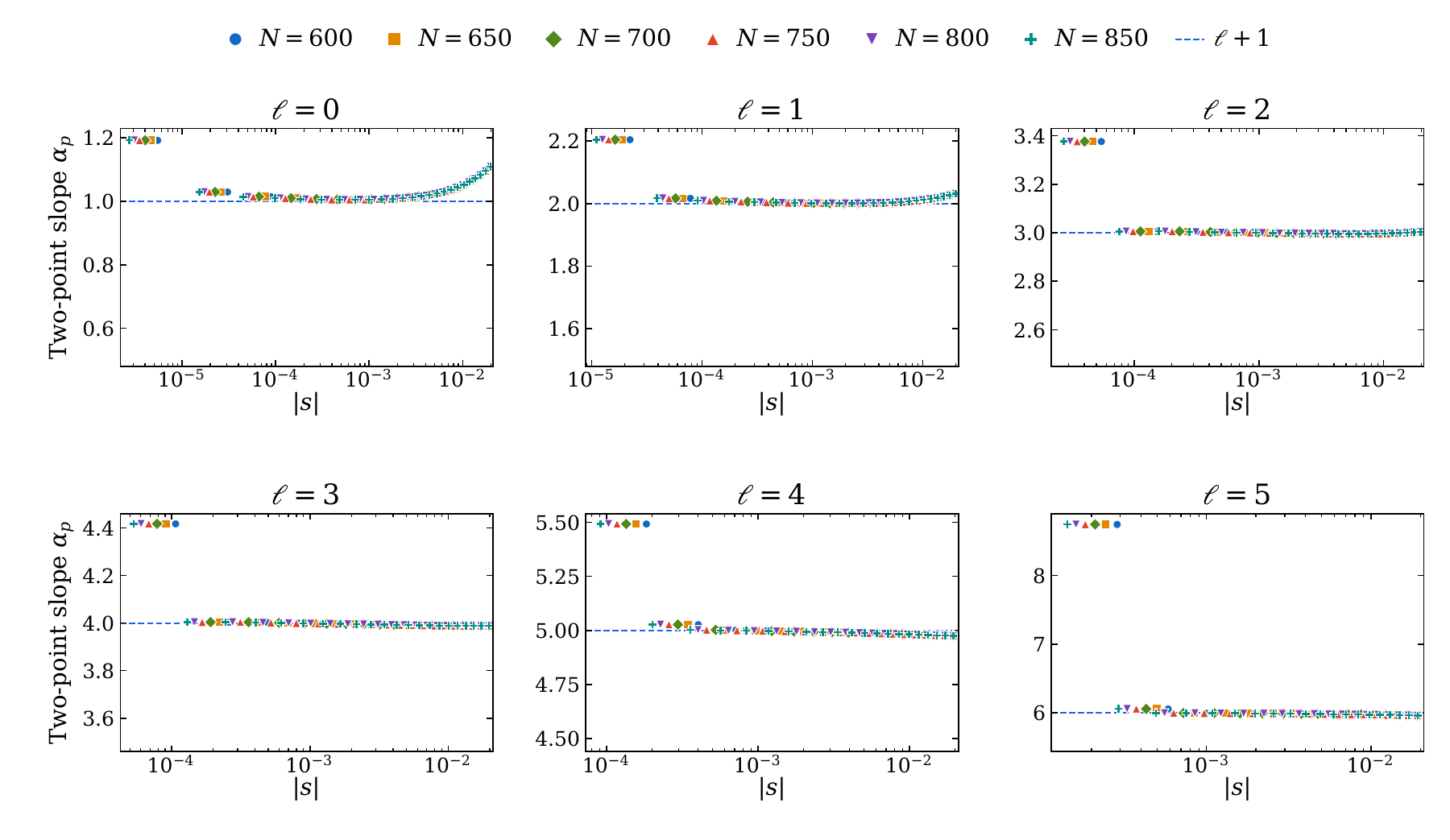}
\caption{two point slopes for various $\ell$ and the number of grid at the null infinity limit. Blue dashed lines mark the analytic prediction $\ell+1$.}
\label{fig:rhoslopeNL}
\end{figure*}

Figures~\ref{fig:rhoslopeTL} and \ref{fig:rhoslopeNL} demonstrate the behaviour of $\alpha_p$ at timelike and null infinity, respectively. We label the frequency intervals by $p$, starting with $p=1$ for the two lowest frequencies. At timelike infinity, the slopes are consistent across grid resolutions and agree closely with the analytic prediction for $p \geq 2$ when $\ell=0$, and $p \geq \ell+1$ when $\ell \geq 1$. At null infinity, the slopes agree with the analytic prediction for $p \geq 2$ for all multipoles shown. The discrepancies at the lowest frequencies may reflect the limited resolution of the discrete spectrum near the branch
point at $s=0$.

\textbf{Discussion.---} We investigated how the low-frequency, purely imaginary eigenvalues of the Chebyshev pseudospectral discretization encode the branch-cut contribution to late-time tails. We reconstructed the Green's function from the numerical eigenvalues and eigenvectors and used
its residues to estimate the discontinuity across the branch cut. The logarithmic slopes of the resulting spectral-density-like quantity are consistent with the leading low-frequency scalings $|s|^{2\ell+2}$ at timelike infinity and $|s|^{\ell+1}$ at null infinity, in agreement with the analytic predictions. The largest discrepancies occur in the lowest frequency intervals. 

To clarify the origin of these discrepancies, it would be worthwhile to examine how the lowest-frequency estimates depend on grid resolution and the choice of spectral weights. Another interesting direction is to extract the coefficients
of the leading and subleading terms in the low-frequency expansion, including logarithmic corrections, and compare them with the analytic predictions of Ref.~\cite{Casals:2015nja}. We also aim to extend our analysis beyond the low-frequency regime to explore a broader range of frequencies along the branch cut. A further direction is to reconstruct the time-domain response by combining the quasinormal-mode contributions with the branch-cut contribution obtained from the discrete spectrum. Such a reconstruction would allow us to investigate whether the discrete spectrum captures both the decay rates and the amplitudes of the late-time tails. Ultimately, we hope to extend this framework to gravitational perturbations and explore its relevance to gravitational-wave signals.

\noindent\textbf{\textit{Acknowledgments.}}\\ 
{M.P. would like to thank Sunjay Lee for critical discussion and Seong-Chan Park for helpful discussion. This work was supported by IBS, the Institute for Basic Science (Grant No. IBS-R018-Y1) and by the National Research Foundation of Korea (Grant No.: RS-2025-00556091, RS-2025-00564350, RS-2026-25572374). We appreciate APCTP for its hospitality during the completion of this work.}
\hfill

\newpage
\bibliography{LateTimeRef}

\end{document}